\documentclass[aps,twocolumn,superscriptaddress,nobibnotes,a4paper]{revtex4-2}

\usepackage{graphicx}
\usepackage{dcolumn}
\usepackage{bm}
\usepackage{color}
\usepackage{hyperref}

\begin{document}

\title{Low-noise, high efficiency microwave-to-optics quantum transduction}

\author{Georg Arnold}
\author{Thomas Bauer}
\author{Roel Burgwal}
\author{Eugenio Cataldo}
\author{Salvatore Cianci}
\author{Reza Hajitashakkori Kenari}
\author{Cau\^{e} M. Kersul}
\author{Mohammad Kobba}
\author{Devashish Mantri}
\author{Filippo Michelacci}
\author{Phuong-Linh Nguyen}
\author{Kamal Pandey}
\author{Kiki L. Schuurman}
\author{Mariya Sholkina}
\author{Julia Slawinska}
\author{Taryn V. Stefanski}
\author{Merve Tamer}
\author{Thierry C. van Thiel}
\author{Anna Timiani}
\author{Anjana Uday}
\author{Hannah L. Weaver}
\author{Mahnaz Zarrinfar}
\author{Beer O. de Zoeten}
\author{Roberto Zurita}
\author{Simon Gr\"oblacher}
\email{simon@qphox.eu}
\author{Robert Stockill}
\email{rob@qphox.eu}
\author{Mathilde Lemang}
\email{mathilde@qphox.eu}
\author{Matthew J. Weaver}
\email{matthew@qphox.eu}
\affiliation{QphoX B.V., Elektronicaweg 10, 2628XG Delft, The Netherlands}

\begin{abstract}
With the limits of large monolithic superconducting quantum processors coming into view, distributed quantum computing with microwave-optical links offers promising routes to scalable quantum computation. A key challenge in the development of these links is the requirement for high efficiency transduction between microwave and optical frequencies with low added noise. The introduction of a mechanical mode as an intermediary can help tackle both requirements at the same time. Here, we realize quantum transducers through nanofabricated optomechanical crystals coupled to a microwave resonator via a piezo-electric block, which support photon-to-photon conversion efficiencies exceeding 10\% with only 2 $\mu W$ of optical pump power. To reduce the added noise from the transduction process, we implement two separate approaches:\ electromechanical cooling and substrate thermalization via a two-dimensional optomechanical shield. The two-dimensional device maintains ground-state operation of the mechanical mode up to 3\% transduction efficiency, while the electro-mechanically cooled device has an input-referred added noise of 0.13 for a transduction efficiency of 0.15\%. The low added noise demonstrated here already meets the threshold for heralded entanglement generation between remote qubits and in combination, the two routes represent a significant step towards distributed quantum computation.
\end{abstract}

\maketitle


\section{\label{sec:level1}Introduction}
\begin{figure*}
\includegraphics[width=0.8\linewidth]{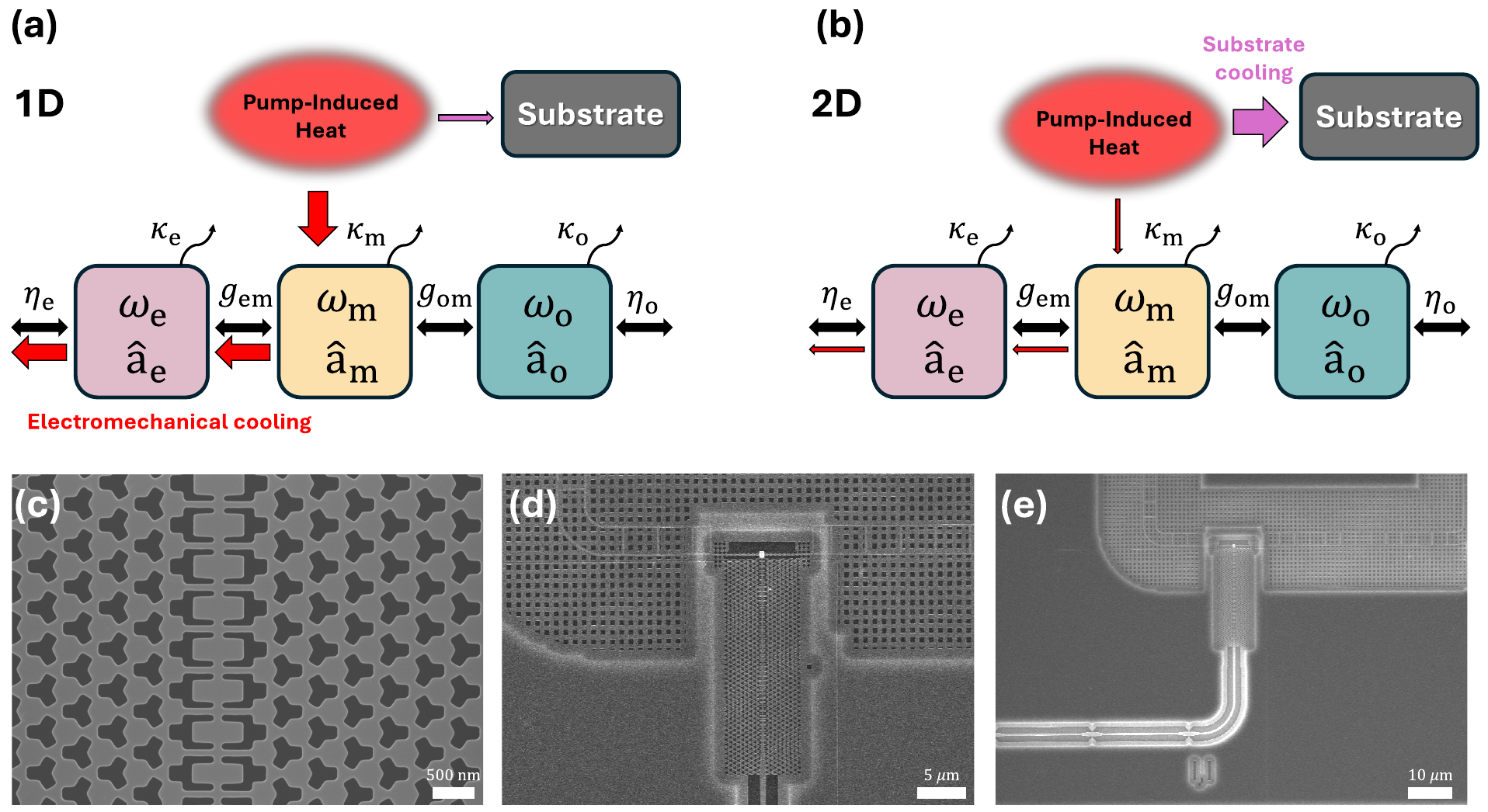}
\caption{\textbf{A mechanically-mediated transducer.} \textbf{(a)} Schematic representation of the three coupled modes involved in the bidirectional transduction of optical and microwave photons. The electrical, mechanical and optical modes feature a field operator $\hat{a}_{\rm{e}}$, $\hat{a}_{\rm{m}}$, $\hat{a}_{\rm{o}}$, as well as resonances $\omega_{\rm{e}}$, $\omega_{\rm{m}}$, $\omega_{\rm{o}}$, respectively. All the modes have loss rates $\kappa$, while the electrical and optical modes are coupled to external channels with efficiency $\eta_{\rm{e/o}}$ and to the mechanical mode via coupling rates $g_{\rm{em/om}}$. For an integrated device based on a 1D optomechanical crystal design, the heat generated by the optical pump is not efficiently dissipated by the substrate. However, an efficient electromechanical interface can lead to the cooling of the device via the microwave resonator, as shown by the red arrows funneling the heat to the microwave waveguide. \textbf{(b)} Same schematic representation shown in panel (a) but for a 2D transducer design. The improved thermal anchoring to the substrate makes the latter an efficient sink for the pump-induced heat. \textbf{(c)-(e)} SEM images of a 2D transducer device at decreasing magnifications, showing the optomechanical crystal and phononic shields (c), the full optomechanical cavity with the piezoelectric lithium niobate block and suspended microwave resonator leads (d), and the butt-coupled optical waveguide providing optical access to the cavity (e).}
\label{fig:1}
\end{figure*}

A critical link in the realization of optical interconnects between quantum processors is the transduction of single photons between the microwave frequencies of the processor and the optical frequencies of fibers. Through this transduction step, optically heralded entanglement distribution protocols could project previously isolated qubits in remote processors into highly entangled states, which can then be consumed either for data transfer or remote gate operation. Distribution of high fidelity entanglement requires far sub-photon added noise in the transduction process~\cite{Zeuthen2020}, while useful integration within algorithms also necessitates high-rate distribution and high efficiency transduction~\cite{Ang2024}. Furthermore, integrating and scaling transduction devices demands fully integrated device manufacture, high degrees of reproducibility, and minimal heat dissipation, owing to the available cooling power at millikelvin temperatures. These stringent requirements have motivated research into a large number of physical systems that could support them simultaneously~\cite{Han2021,Kurizki2015,Lambert2020,Chu2020}.

Direct electro-optic transduction, via devices employing the Pockels effect, offers an attractive route in terms of fabrication complexity and scalability; however, these materials suffer from a small single-photon coupling rate between the two modes, requiring very low-loss resonant modes or a strong optical pump, which negatively affects the added noise and the heating of the sample ~\cite{Rueda2016, Fan2018, Hease2020}. Using integrated mechanical resonators as an intermediary between microwave and optical photons has been particularly successful in overcoming these limitations~\cite{Mirhosseini2020,Jiang2023,Zhao2024,Forsch2020}. This approach is based on optomechanical interactions which have been used to provide a quantum interface between telecom light and mechanical motion~\cite{Chan2011}, enabling distant entanglement between devices~\cite{Riedinger2018}, and forming an optical telecom memory~\cite{Wallucks2020}. The achieved optomechanical single photon conversion rates exceed the direct opto-electric conversion rate in nonlinear materials by several orders of magnitude. By adding a piezo-electric element, such as lithium niobate, strong coupling between this mechanical mode and a microwave resonator~\cite{Weaver2024} can be realized. Similar devices leveraging different piezoelectric interfaces have been shown to enable opto-electronic entanglement via two-mode-squeezing between the optical and mechanical modes~\cite{Meesala2024a}.

The basic working principle of such a piezo-optomechanical transducer and a schematic of the relevant modes for the transduction process are shown in Figure~\ref{fig:1}. Here an input signal at microwave frequencies, $\omega_{\rm{e}}$, is converted to an output signal at optical frequencies, $\omega_{\rm{o}}$, mediated by a confined mechanical mode, $\omega_{\rm{m}}$. This bidirectional conversion process is enabled by the presence of an optical pump field at frequency $\omega_{\rm{L}}$, set to match the frequency difference between the microwave and optical modes. Efficient frequency conversion requires the combination of high-cooperativity interfaces between the confined modes of the system, and over-coupled resonators in both the optical and microwave domain. The inclusion of an intermediate mechanical mode provides access to efficient coupling mechanisms: piezoelectricity for electromechanical coupling, and a combination of photoelastic and moving boundary coupling for optomechanical coupling~\cite{Vainsencher2016, Jiang2020, Forsch2020, Han2020, Mirhosseini2020, Stockill2022, Jiang2023, Weaver2024}. Combined with the small damping rate $\kappa_{\rm{m}}$ of nanomechanical modes, these coupling mechanisms allow for high cooperativity interfaces while keeping optical pump powers well below the cooling power limit of the dilution refrigerator environment. In addition, they enable the use of fast out-coupling rates from the optical and microwave resonators. This comes at the expense of an additional resonance in the system and slightly more complex device fabrication. Similarly to quantum optomechanics experiments, the main limitation of these devices is the residual heat dissipation from the optical pump laser, resulting in a trade-off between transduction efficiency and added noise~\cite{Zeuthen2020, Wu2020}. Strategies to overcome this obstacle have involved both release-free optomechanical crystal structures thermally anchored to the substrate~\cite{Burger2025, Burger2026, Kolvik2026}, as well as two-dimensional (2D) suspended optomechanical crystal (OMC) devices~\cite{Chan2011,Meenehan2014,Ren2020}. The superior thermal performances of 2D OMCs compared to one-dimensional (1D) suspended systems can be understood by looking at the thermalization dynamics of the optically-induced bath, involving three-phonon scattering processes of higher frequency modes~\cite{MacCabe2020}, with FEM simulations showing an increase of more than a factor of 40 in thermal conductance~\cite{Ren2020}. However, despite these promising results, no integrated release-free or suspended 2D microwave-to-optics transducer has proven to meet the benchmarks achieved by 1D suspended structures.    

In this article, we report on the improved performance of quantum transducers based on 1D suspended optomechanical crystals, as well as on the design and fabrication of a novel set of 2D quantum transducers based on a 2D OMC design. We compare the quantum transduction properties of systems based on these two forms of mechanically mediated quantum transducers. Both our state-of-the-art 1D and 2D realisations provide sub-photon input referred noise, which we verify via single-photon level conversion at cryogenic temperatures, while the thermal noise of the devices is restricted through distinct mechanisms. In the former, high cooperativity coupling between the mechanical mode and an overcoupled microwave resonator provide electromechanical cooling of the mechanical mode (Fig.~\ref{fig:1}(a))~\cite{Zhao2024, Zhong2020, Han2020, Xu2020a}, while in the latter strong thermalization of non-resonant mechanical modes inhibit the build up of thermal population (Fig.~\ref{fig:1}(b)), thanks to the increased number of thermal links near the optical defect~\cite{MacCabe2020}. The transducers presented in this work simultaneously increase the efficiency of transduction by a factor of 30 and decrease the input-referred added noise by a factor of 30 compared to our previous work with a similar transduction platform~\cite{Weaver2024}. Collectively, these results mark a major step towards high efficiency, ultra-low added noise quantum transducers that leverage both mechanical thermalization and high electromechanical cooperativity.

Representative scanning electron microscope images of a 2D quantum transducer are shown in Fig.~\ref{fig:1}(c-e). The optomechanical interface is formed by a photonic-phononic crystal fabricated from a 220-nm thick suspended silicon layer. The co-located optical (mechanical) resonance at 198 THz (6.46 GHz) are interacting through a combination of photo-elastic and moving-boundary coupling. The optical mode is accessed in reflection from a butt-coupled optical waveguide. In order to realise an electromechanical interface the resonator is designed to form an incomplete bandgap for the confined phonon mode in one direction (up in Fig.~\ref{fig:1}(c,d)), enabling coupling via a phononic waveguide to a piezoelectric block of lithium niobate. This block is in turn contacted with superconducting pads which form the open end of a half-wavelength resonator fabricated from niobium titanium nitride. This resonator is fabricated in a ladder structure to enable tuning to match the mechanical mode frequency via magnetic field induced current in the rungs of the ladder~\cite{Xu2019}. The microwave resonator is suspended to reduce loss from the buried oxide layer. Finally, this microwave resonator is capacitively coupled to an open-ended coplanar waveguide,  allowing the device to be wirebonded to a PCB breakout. The whole device footprint, which is dominated by the microwave resonator, is smaller than 0.1 $\rm{mm}^2$. The device is fabricated from a wafer of lithium niobate bonded to silicon-on-insulator, allowing for parallel fabrication of large numbers of channels simultaneously. Post fabrication, the device is cooled to millikelvin temperatures in a dilution refrigerator, and the optical waveguide is accessed via coupling from a lensed single mode fiber (see Supplementary Materials \ref{SI:setup} for details on the setup and measurement configuration). The design and fabrication of the 1D transducer follows closely to the device used in reference~\cite{Weaver2024}.

\section{\label{sec:level2} 1D transducer}
\begin{figure*}
\includegraphics[width=0.8\linewidth]{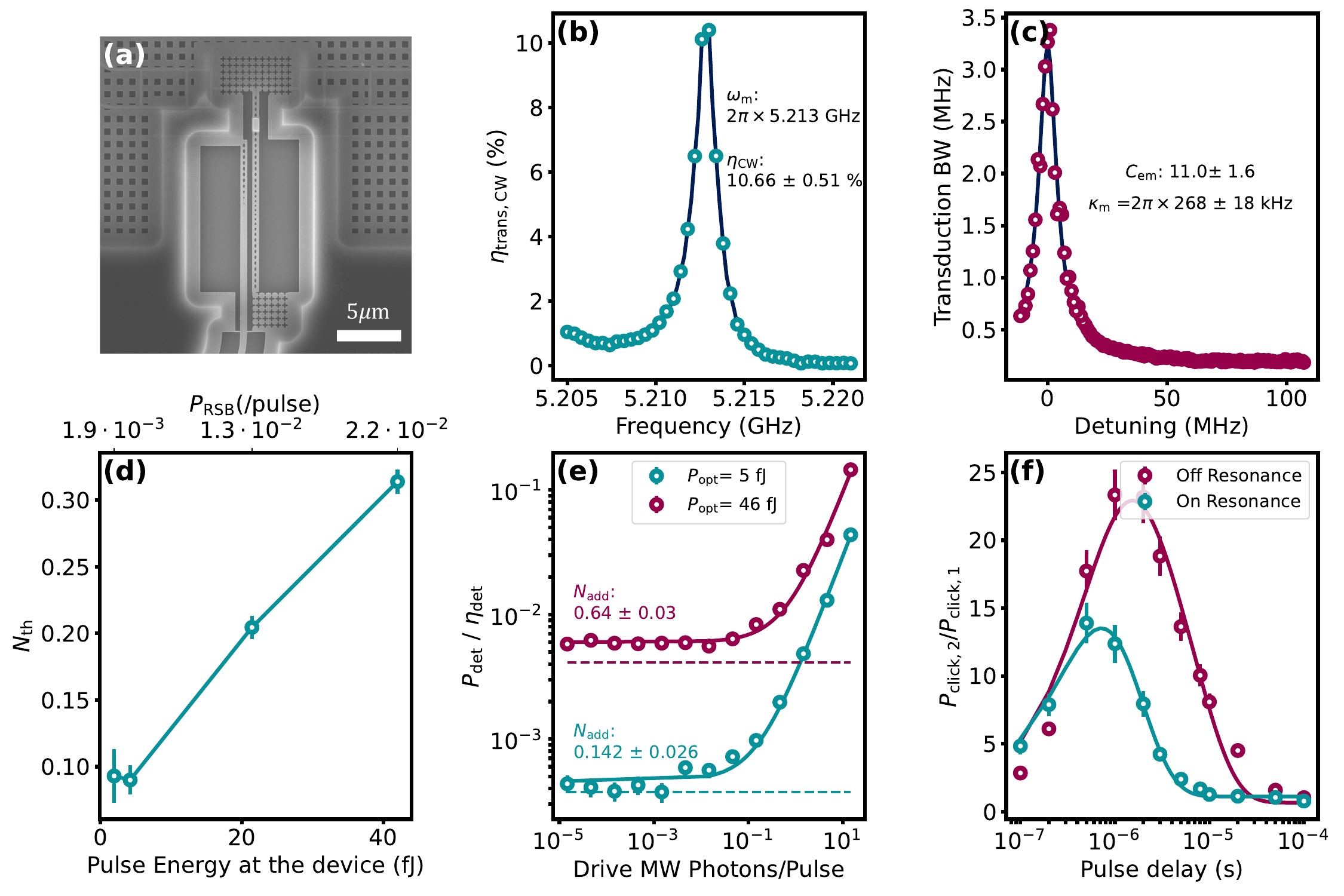}
\caption{\textbf{Characterization of a 1D transducer device.} \textbf{(a)} SEM image of a transducer device based on a 1D optomechanical crystal design. The crystal is evanescently coupled to a nearby optical waveguide, while the lithium niobate piezoelectric block sitting on top of the nanobeam provides the connection to the superconducting microwave resonator. \textbf{(b)} CW transduction efficiency $\eta_{\rm{trans,CW}}$ evaluated with a red-detuned $2 \ \mu W$ optical pump. The maximum transduction efficiency of 10.66 $\pm$ 0.51 \% is achieved when the microwave resonator is tuned fully on resonance with the mechanical mode $\omega_{\rm{m}}$ = $2\pi\times5.213$~GHz. \textbf{(c)} Low-optical-power CW transduction bandwidth as a function of the detuning of the microwave resonator from the mechanical mode. Away from resonance, the bandwidth approaches the intrinsic mechanical linewidth $\kappa_{\rm{m}}$, while the relation with the maximum bandwidth achieved on resonance can be used to estimate the 
electromechanical cooperativity $C_{\rm{em}}$. \textbf{(d)} Phonon population $N_{\rm{th}}$ of the mechanical mode as a function of pump pulse energy, estimated from the asymmetry of scattered photons from red- and blue-detuned 40-ns-long optical pulses. For all the employed pump energies the mechanical mode remains in the ground state ($N_{\rm{th}} <$ 1). The top axis shows the corresponding optomechanical scattering probabilities. \textbf{(e)} Probability of generating an optical photon when operating the device in a pulsed regime. The upconverted optical photons are monitored as a function of the number of input microwave photons contained in a 280-ns-long microwave pulse. The relationship between the pulsed transduction efficiency and the residual output photon probability, for strongly attenuated microwave driving, can be used to estimate the input-referred added noise $N_{\rm{add}}$. Values of $N_{\rm{add}}$ lower than unity were measured for optical pump energies up to 46 fJ. A different estimation of $N_{\rm{add}}$ based on $N_{\rm{th}}$ and on the simulated electromechanical loading efficiency $\eta_{\rm{em}}$, is shown as a dashed line for both of the displayed pump energies. \textbf{(f)} Ratio between the probabilities of detecting two scattered 40-ns-long optical photons as a function of the delay between the two. The trend captures the delayed heating of the device, showing faster re-thermalization dynamics when the microwave resonator is tuned on resonance with the mechanical mode, compared to the off-resonant case (detuning $>$ 100 MHz). From the bi-exponential fit of the two datasets we obtain a reduction of the decay time from 6.7 $\mu$s to 1.4 $\mu$s, confirming the presence of an electromechanical cooling mechanism.}
\label{fig:2}
\end{figure*}

The key characterization measurements and performance of the 1D mechanically mediated transducer is shown in Figure~\ref{fig:2}. The simulated optomechanical coupling strength reaches up to $g_{0}$ = $2\pi\times 890$~kHz. We further simulate mechanical and optical modes of the full device and sweep the width of the lithium niobate block to ensure mechanical hybridization between the block and optomechanical cavity. At cryogenic temperatures the optical resonance of the 1D transducer is measured at $\lambda_{\rm{o}}$ = 1554.914~nm ($\nu_{\rm{o}} = 2\pi\times 192.81$~THz), and is overcoupled to a nearby optical waveguide with an external (internal) coupling rate of $\kappa_{\rm{o,e}} = 2\pi\times 1.212$~GHz ($\kappa_{\rm{o,i}} = 2\pi\times 1.034$~GHz). The microwave resonator is tunable between $5.15$~GHz and $5.37$~GHz, and is strongly overcoupled, with an external (internal) coupling rate $\kappa_{\rm{e,e}} = 2\pi\times 9.79$~MHz ($\kappa_{\rm{e,i}} = 2\pi\times 0.94$~MHz). A scanning electron microscope (SEM) image of a full 1D transducer device is shown in Figure~\ref{fig:2}(a), while the spectra of the optical and microwave resonators can be found in Supplementary Materials \ref{SI:resonators}.

 Transduction between optical and microwave frequencies, which is most efficient for microwave frequencies close to the resonance of the optically active mode, is maximised by matching the frequency of the tunable microwave resonator with this mode. The bidirectional transduction efficiency between microwave waveguide and photonic waveguide, measured for an input optical power of $P_{\rm{opt}} = \rm{2.0}\,\mu W$ as a function of microwave frequency is shown in Figure~\ref{fig:2}(b), peaking at a value of 10.66 $\pm$ 0.51 $\%$ for a microwave frequency of $2\pi\times 5.213$~GHz. The transduction efficiency is obtained by using both microwave-to-optical and optical-to-microwave conversion to calibrate optical and microwave path losses and gains (more information in the Supplementary Materials~\ref{SI:CW} and \cite{Weaver2024}). This large conversion efficiency is a result of simultaneously obtaining large electro-mechanical and opto-mechanical cooperativities. Insight into the electromechanical cooperativity is obtained by measuring the width of the transduction peak as a function of detuning between the microwave resonator and the mechanical mode, as shown in Figure~\ref{fig:2}(c). As the system operates in the fast cavity limit ($\kappa_{\rm{e}} > g_{\rm{em}}$), the resonant interaction between the mechanical and microwave mode results in a broadening of the mechanical mode, rather than a splitting (as observed in \cite{Weaver2024}). Off resonance the transduction width is given by the optically-enhanced mechanical damping rate ($\kappa_{\rm{m}}(1 + C_{\rm{om}})$, where $C_{\rm{om}} = 4g_{\rm{om}}^2/\kappa_{\rm{m}}\kappa_{\rm{o}}$ is the optomechanical cooperativity), while on-resonance with the microwave resonator the width is given by $\kappa_{\rm{m}}(1 + C_{\rm{om}} + C_{\rm{em}})$, where $C_{\rm{em}} = 4g_{\rm{em}}^2/\kappa_{\rm{m}}\kappa_{\rm{e}}$ is the electromechanical efficiency. The increase in transduction bandwidth on resonance demonstrates an electromechanical cooperativity of $C_{\rm{em}} = 11.0 \pm 1.6$, corresponding to an electromechanical coupling rate of $g_{\rm{em}} = 2\pi\times 2.81 \pm 0.23$~MHz. 

While we observe high transduction efficiency under continuous optical drive, the absorption of the optical pump light introduces excess thermal population in the mechanical mode of the transducer, which can overwhelm single-photon level signals. To counter this, we move to a pulsed operation, where we use 40-ns-long optical pump pulses to convert the signal, spaced by 60 $\mu$s to allow the device to re-thermalise to the millikelvin environment inside the dilution refrigerator. Operating at the single-photon level, we change the detection scheme of the upconverted signal from heterodyne to single photon detection. For this, we employ two 40-MHz-wide fiber-based Fabry-P\'{e}rot resonators in series locked to the cavity resonance to suppress the reflected optical pump by 90.6~dB, and detect the upconverted photons using superconducting nanowire single photon detectors (SNSPDs). More information on this detection scheme can be found in~\cite{Weaver2024}. 

The remaining thermal occupation of the transducer during pulsed operation can be measured from the asymmetry of scattered photons from blue- and red-detuned driving of the transducer (as in~\cite{Riedinger2016}), which compares the rate of thermally-induced to spontaneous scattering from the optomechanical device. The thermal occupations that result from this scattering are plotted in Figure~\ref{fig:2}(d), showing a drop in occupation to $\sim$0.1 phonons for pulse energies $<20$~fJ. The top axis of the figure displays the corresponding optomechanical scattering probability for these pulse energies (extracted via calibrating the optical path losses between the device and the SNSPDs). For increased pump powers, the thermal occupation during the pulse increases, but the mechanical mode remains predominantly in the ground state ($N_{\rm{th}} < 1$).

While the low thermal occupation of the device is a prerequisite for quantum transduction, the relevant quantity for signal conversion is the input-referred added noise $N_{\rm{add}}$. This quantity must be below unity to convert a quantum signal through the device, with upconversion benefitting from the fact that microwave input signals are attenuated less than optical inputs, due to higher cooperativities, before the addition of noise. Low input-referred added noise, therefore, requires both the thermal population of the device to be well below one phonon, as well as a highly efficient transfer from an input microwave photon to the confined mechanical phonon. The combination of high electromechanical cooperativity and overcoupled microwave resonator suggests a high electromechanical efficiency; as the only directly accessible quantity is the output-referred noise, by converting single-photon-level microwave pulses to the optical domain we are instead able to find the input-referred added noise, confirming it to be below unity. In order to do this, we send in a square microwave pulse before our red-detuned optical upconversion pulse. We set the microwave pulse length to 280~ns to ensure the maximum conversion efficiency from a 40-ns-long upconversion pulse.  The resulting output photon probability when we sweep the amplitude of the microwave pulse (corresponding to the number of microwave photons in the pulse) for both 5~fJ and 46~fJ optical drive energy is displayed in Figure~\ref{fig:2}(e). Fitting the output photon probability, we extract an input-referred added noise of $0.142\pm0.026$ ($0.640\pm0.030$) for a input pulse energy of 5~fJ (46 fJ). Notably, these added noise values agree very well with our expected added noise values, based on estimates of the electromechanical efficiency $\eta_{em}$ from the electromechanical cooperativity we measure from continuous wave transduction (see Supplementary Materials~\ref{SI:eta_em} for details on the theoretical model). These estimations are shown by the horizontal dashed lines in Figure~\ref{fig:2}(e).

\begin{figure*}
\includegraphics[width=.8\linewidth]{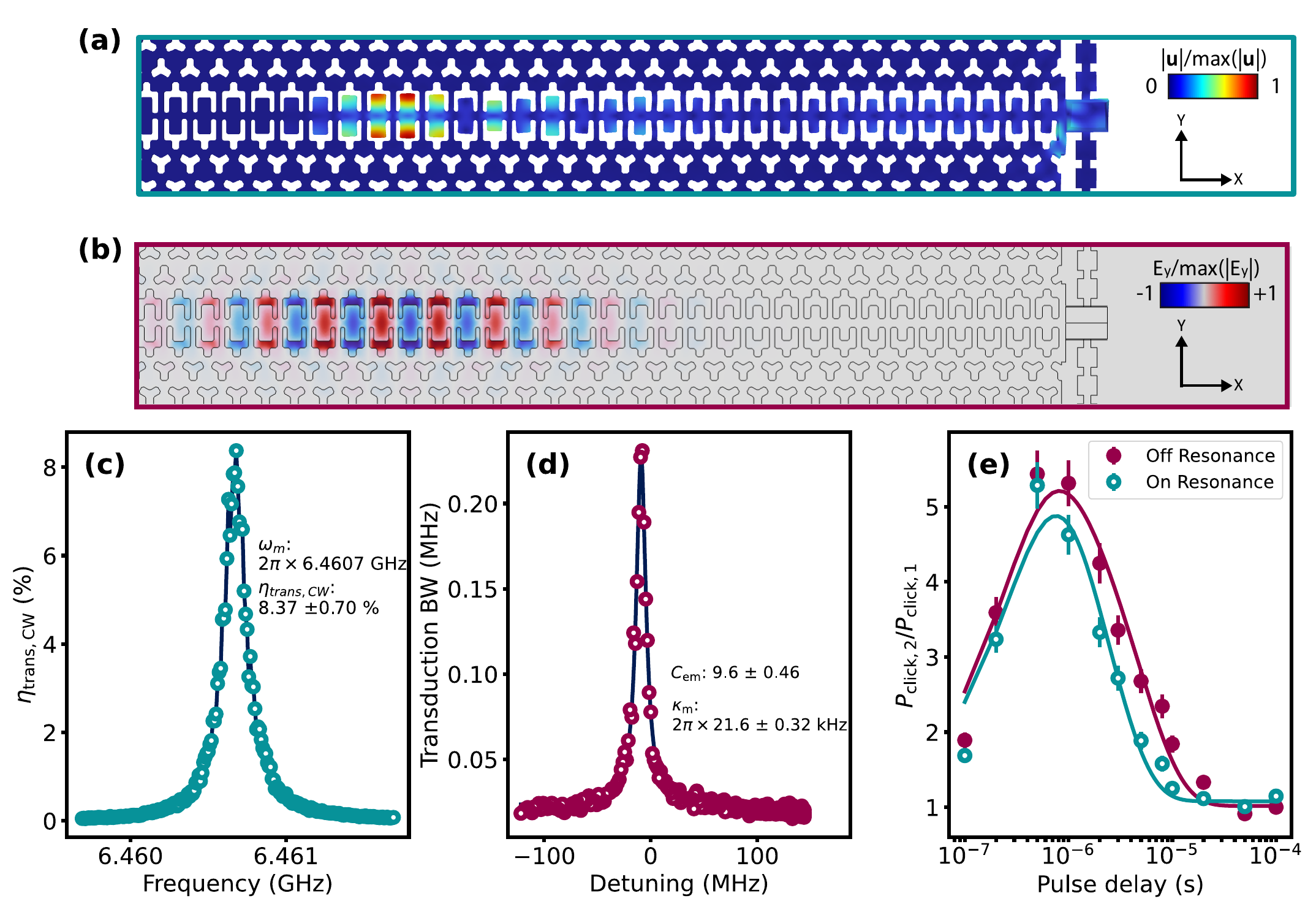}
\caption{\textbf{Characterization of a 2D transducer device.} (\textbf{a}) Simulated  mechanical mode of the 2D OMC. The color represents the absolute value of the mechanical displacement. (\textbf{b}) Simulated vertical field ($E_y$) of the optical mode. (\textbf{c}) CW transduction efficiency $\eta_{\rm{trans,CW}}$ evaluated with a red-detuned 2.0 $\mu W$ optical pump. The maximum transduction efficiency of 8.37 $\pm$ 0.70 \% is measured with the microwave resonator on resonance with the mechanical mode at $\omega_{\rm{mw}} = 2\pi\times6.4607$~GHz. (\textbf{d}) CW transduction bandwidth as a function of the detuning of the microwave
resonator from the mechanical mode. Values of $\kappa_{\rm{m}}$ and $C_{\rm{em}}$ are extracted in the same way as Figure~\ref{fig:2}(c) (\textbf{e}) Ratio of click probabilities for two optical pulses spaced by a variable pulse delay. The microwave resonator is tuned to either be on resonance or off-resonance (detuning $>$ 100 MHz) with respect to the mechanical mode. A bi-exponential curve is fitted to both datasets. The fitted rise- and decay-times for the resonant (off-resonant) condition are 0.41 $\mu s$ (0.29 $\mu s$) and 2.2 $\mu s$ (4.6 $\mu s$).}
\label{fig:3}
\end{figure*}

The quantum-compatible thermal performance of the transducer is aided by the efficient electromechanical interface providing an extra cooling path for the device, via the microwave resonator. This phenomenon is shown in Figure~\ref{fig:2}(f) where the ratio between the scattering probabilities of successive 40-ns-long red-detuned pulses are plotted as a function of the time delay between the two, while keeping a fixed overall repetition time of 200 $\mu$s. When the microwave resonator is detuned away from the resonance, delayed heating of the device peaks around 1-2~$\mu$s after the initial excitation, resulting in a higher scattering rate for the second pulse, with the transducer re-thermalising only after about 100~$\mu$s. On the other hand, tuning the microwave resonator on-resonance with the optomechanically-active mode of the nanobeam both reduces the maximum delayed heating (as shown by the smaller ratio), and it increases the rate at which the device re-thermalises, allowing for pulsed repetition times as low as 20~$\mu s$. Fitting these data with a phenomenological bi-exponential curve we can gain more insight on the dynamics of this effect~\cite{Stockill2019}. The reduced decay time, going from 6.7~$\mu s$ to 1.4~$\mu s$, when moving from a detuned to an on-resonance microwave resonator, confirms the role of the electromechanical interface in providing an extra path for cooling.

\section{\label{sec:level3}2D transducer}

One approach for improving the thermal performance beyond the limits of 1D transducers is to increase the thermal anchoring to the substrate. 2D OMCs have been shown to be less affected by residual heating and allow higher repetition rates compared to 1D OMCs~\cite{Ren2020}. Motivated by these advances, we have integrated a 'b-dagger' type 2D OMC~\cite{Mayor2025} in our piezo-optomechanical transducer design using the same material stack. To allow a direct comparison with the 1D transducer, we characterize the performance of the 2D transducer using the same experimental methods as described in Section~\ref{sec:level2}. 

Figures~\ref{fig:3}(a,b) show the design of the 2D OMC and its simulated optical and mechanical modes. The simulation for the 2D device predicts optomechanical coupling strengths of up to $g_{0}$ = $2\pi\times510$ kHz. The optical cavity is butt-coupled to an optical waveguide. At cryogenic temperatures, we find a critically coupled optical mode ($\kappa_{\rm{o,e}}=\kappa_{\rm{o,i}}=2\pi\times1.768$~GHz) at $\lambda_{\rm{o}}$ = 1516.013~nm. 

Using the same optical power as for the 1D transducer ($P_{\rm{opt}}$ = 2.0~$\mu W$), we measure a maximum CW transduction efficiency of $\eta_{\rm{trans,CW}}$ = 8.37 $\pm$ 0.70 \% for an optically active mechanical mode at $2\pi\times6.4607$~GHz (cf.\ Figure~\ref{fig:3}(c)). This efficiency shows that we can maintain a high transduction efficiency that is comparable to the 1D transducer while improving the thermal anchoring. 

Again, we use the broadening of the transduction bandwidth to extract the electromechanical cooperativity $C_{\rm{em}}$. From the peak transduction bandwidth on resonance, shown in Figure~\ref{fig:3}(d), we extract $C_{\rm{em}}$ = 9.56 $\pm$ 0.46, which corresponds to an electromechanical coupling of $g_{\rm{em}}$ = $2\pi\times0.803$ $\pm$ 0.020~MHz. We attribute the lower $g_{\rm{em}}$ compared to the 1D transducer to the design of the lithium niobate block not being fully optimized for the mechanical mode of interest, suggesting less electromechanical cooling for the 2D transducer. 

We probe the heating and cooling dynamics by repeating the pulse delay measurement (see Figure~\ref{fig:2}(f)), which measures the effects of delayed heating by exciting the transducer with two optical pulses spaced by a variable pulse delay time. The results are shown in Figure~\ref{fig:3}(e) for both an on- and off-resonant microwave resonator. The fitted decay times are 4.6~$\mu s$ (2.2~$\mu s$) for the off-resonant (resonant) case. While there is some effect of electromechanical cooling on the delayed heating, the difference between the on- and off-resonant conditions is significantly smaller in the case of the 2D transducer (factor 2.1 reduction in decay time) versus the 1D transducer (4.8), which indeed points to less relaxation of the thermal phonon population through the microwave resonator. However, both the on- and off-resonant condition have a lower maximum value for the ratio $P_{\rm{click,2}}/P_{\rm{click,1}}$ compared to 1D. This points to less overall heating, which we attribute to the improved thermal anchoring.

\section{\label{sec:comparison} Thermal performances comparison}

\begin{figure}
\includegraphics[width=1.0\linewidth]{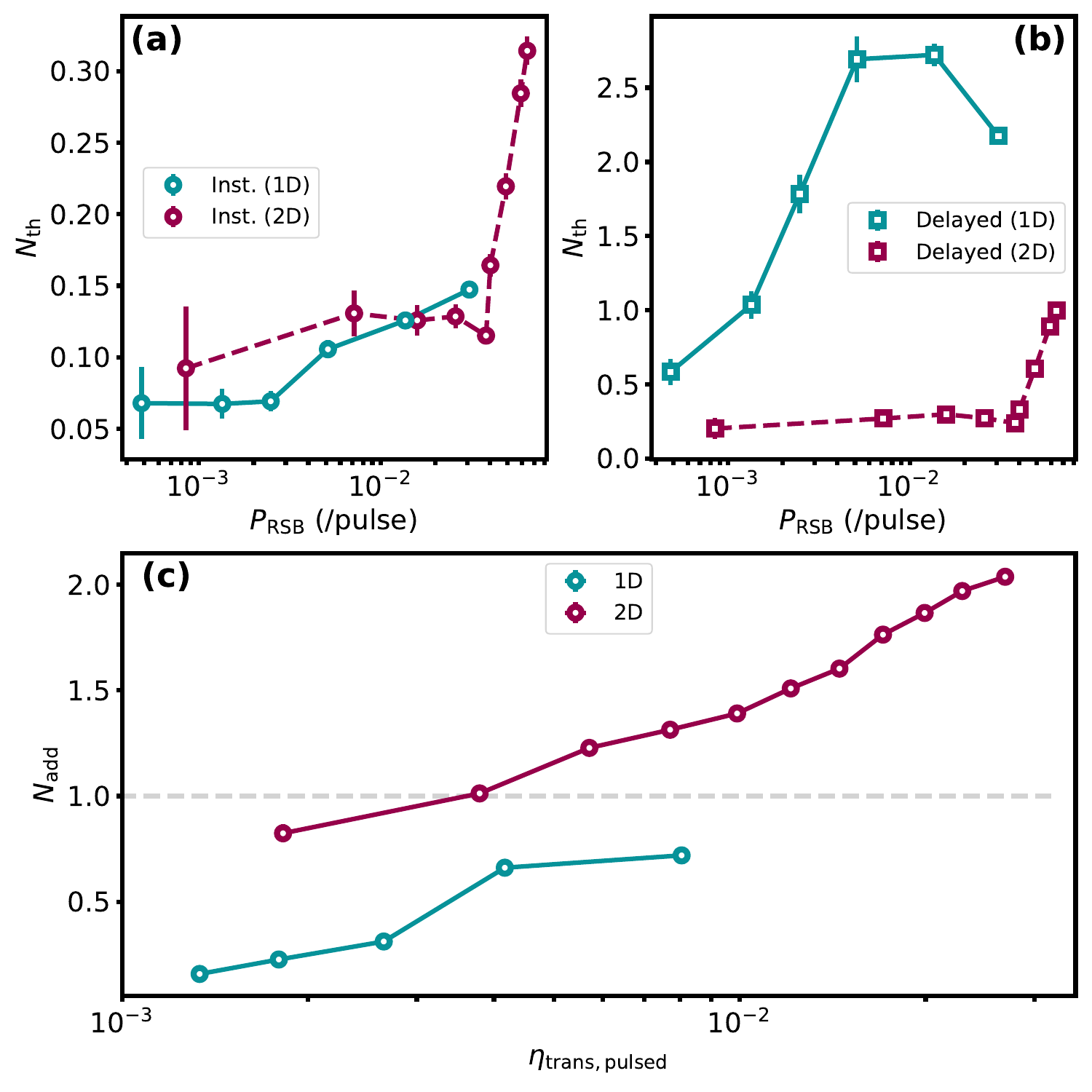}
\caption{\textbf{Comparison of the thermal performances of 1D and 2D transducers} \textbf{(a)} Phonon population of the mechanical mode $N_{\rm{th}}$ as a function of the optomechanical scattering probability on the red sideband per pulse $P_{\rm{RSB}}$. $N_{\rm{th}}$ is evaluated instantaneously for an initial 40-ns-long optical pulse, showing similar thermal population for 1D (cyan) and 2D (magenta) devices. \textbf{(b)} Same as panel (a) but for a later pulse sent 400 ns after the initial one. While the 1D design is affected by a significant delayed heating, the 2D transducer maintains low thermal population for a wide range of scattering probabilities. \textbf{(c)} Input-referred added noise $N_{\rm{add}}$ as a function of pulsed transduction efficiency. The superior electromechanical interface allows the 1D design to keep sub-unity $N_{\rm{add}}$ for internal transduction efficiencies up to 1\%.}
\label{fig:4}
\end{figure}

We are now interested in precisely quantifying the impact of the new 2D design on thermal performances, compared to the results already achieved with the 1D transducer. Despite the reduced electromechanical cooling efficiency, the advantage of the 2D design in terms of overall thermal dissipation becomes apparent when probing the heating dynamics of the device by evaluating the thermal occupation of the mechanical mode at two distinct times. As described for the 1D measurement shown in Figure~\ref{fig:2}{d}, this is achieved by comparing the scattering rates of blue- and red-detuned 40-ns long optical drive pulses. Panel (a) of Figure~\ref{fig:4} shows the thermal population $N_{\rm{th}}$ as a function of different scattering probabilities, driven by an increasing energy per optical pulse, evaluated during the 40-ns pulse for both 1D and 2D devices. The instantaneous thermal occupation of the latter is on par with that of the former, showing a phonon population consistently lower than 0.5, even for the highest pump powers. 

The significant impact of the additional thermal anchoring of the 2D design, compared to the 1D design, becomes apparent when looking at the reduction in delayed heating (see Figure~\ref{fig:4}(b)). Here, the thermal phonon population of the mechanical mode is measured via a second pulse, delayed by 400 ns with respect to the first one shown in panel (a). The probing of the thermal population at a later time is used to evaluate the heating dynamics of the mechanical mode, which would otherwise be inaccessible by just looking at the initial onset. While the 1D transducer rapidly reaches thermal populations well above unity for even the lowest of optical pump energies, the 2D device consistently keeps the phonon number below 1 for scattering probabilities that are 50 times larger than the ones allowed by the 1D design. 

We now repeat the pulsed transduction experiment shown in Figure~\ref{fig:2}(e) for increasing optical pump powers, yielding pairs of values for input-referred added noise $N_{\rm{add}}$ and pulsed transduction efficiency $\eta_{\rm{trans.pulsed}}$. This provides a practical comparison between the 1D and 2D transducer that takes into consideration both the electromechanical and optomechanical interface. The measured values of $N_{\rm{add}}$ for both devices are shown in Figure~\ref{fig:4}(c). While the 1D transducer can approach $\eta_{\rm{trans.pulsed}}=1\%$, while maintaining $N_{\rm{add}} < 1$, this threshold is crossed by the 2D device at $\eta_{\rm{trans.pulsed}} = 0.1821 \pm 0.0010 \%$ already. 

This increased noise at equal efficiency can be attributed to less favorable device parameters. To start, the 1D device has a larger single photon optomechanical coupling rate $g_0$ and a smaller optical linewidth, collectively leading to $\sim$4 times higher optomechanical scattering rates (and efficiency) for the same pulse energy. To compensate, more pump power is needed to achieve similar scattering rates. Yet, as shown in Figure~\ref{fig:4}(a), this does not lead to a significantly elevated thermal population $N_{\rm{th}}$, suggesting most of the expected increase is balanced out by the improved thermal anchoring. In addition to this, however, the 2D transducer has a reduced electromechanical loading efficiency ($\eta_{\rm{mw}}$ = 0.45 for 2D versus 0.78 for 1D, see Supplementary Materials \ref{SI:eta_em}), which results in a less efficient loading of microwave photons into the transducer and a higher input-referred added noise through $N_{\rm{add}} = N_{\rm{th}}/\ \eta_{\rm{em}}$. These two effects are sufficient to explain the difference in the measured values of $N_{\rm{add}}$.

Based on the promising thermal population results, the 2D optomechanical crystal design clearly outperforms the 1D transducer in the efficient dissipation of pump-induced heat via the substrate. With small improvements of the device's electro- and optomechanical interfaces it would therefore be feasible to achieve sub-unity $N_{\rm{add}}$ for higher transduction efficiencies and rates necessary for entanglement distribution protocols.

\section{Outlook}

We have shown that both electromechanical cooling and improved substrate anchoring are effective techniques for reducing the added noise in electro-optomechanical transducers. In the two device designs presented here, one of the cooling methods (\textit{i.e.} thermal anchoring) dominates in the period after an optical pulse. By combining the two techniques, a future device which uses a 2D geometry with an enhanced electromechanical interface for cooling and efficient transduction will not only be able to outperform the two devices shown here but also enable quantum transduction for entanglement distribution protocols. In our 2D device, optimizing the design of the lithium niobate block and the connected silicon structures can raise $g_{em}$ and the $\kappa_o$ can be reduced with improved silicon etching. Further improvements will also include optimized matching of the microwave outcoupling rate to the electromechanical rate. With these enhancements we expect to lower the added noise of the 2D device by a factor of 10 due to electromechanical efficiency and cooling, and simultaneously increase its efficiency by a factor of 10 with optomechanical properties matching other state-of-the art systems based on similar designs~\cite{Ren2020,Mayor2025,Sonar2025,Chen2026}.

Both 1D and 2D optomechanical transducers can upconvert microwave signals with an input-referred added noise below 1, which is crucial for remote entanglement generation. The requirements for connecting microwave qubits over an optical link are varied~\cite{Weaver2025}, but a number of schemes could already be used with the performance of our 1D design~\cite{Krastanov2021,Zeuthen2020}. At the same time, the 2D devices are particularly promising for protocols involving the transmission of time-bin qubits, such as the Barrett-Kok protocol~\cite{Barrett2005}, which require two sequential optical pulses~\cite{Zeuthen2020,Zhong2022}. An improved 2D device, with the same electromechanical properties as the 1D device will therefore be able to support all of these entanglement protocols for heralded entanglement generation. 

Our results reaffirm the promise of piezo-optomechanical transducers for low noise transduction on an integrated and inherently scalable platform. We believe that these transducers will soon be integrated into entanglement links between quantum processors. Microwave-to-optic links are the critical tool to enable distributed and modular quantum computing which extends the applications of large scale quantum computers.

\begin{acknowledgments}
This work was supported in part by Quantum Delta NL (project MEET-Q) and by the European Innovation Council (EIC Accelerator QMODEM project number 190109269).\\

The authors declare the following competing interests: all authors are or have been employed by QphoX B.V. and are, have been or may in the future be participants in incentive stock plans at QphoX B.V.\\
\end{acknowledgments}

During the preparation of this manuscript we became aware of related work on 2-dimensional transducers~\cite{Xie2026}.

\setcounter{figure}{0}
\renewcommand{\thefigure}{S\arabic{figure}}
\setcounter{equation}{0}
\renewcommand{\theequation}{S\arabic{equation}}
\setcounter{table}{0}
\renewcommand{\thetable}{S\arabic{table}}

\clearpage
\newpage

\section{Supplementary Materials}
\subsection{\label{SI:setup}Experimental Setup}

\begin{figure*}
\includegraphics[width=0.5\linewidth]{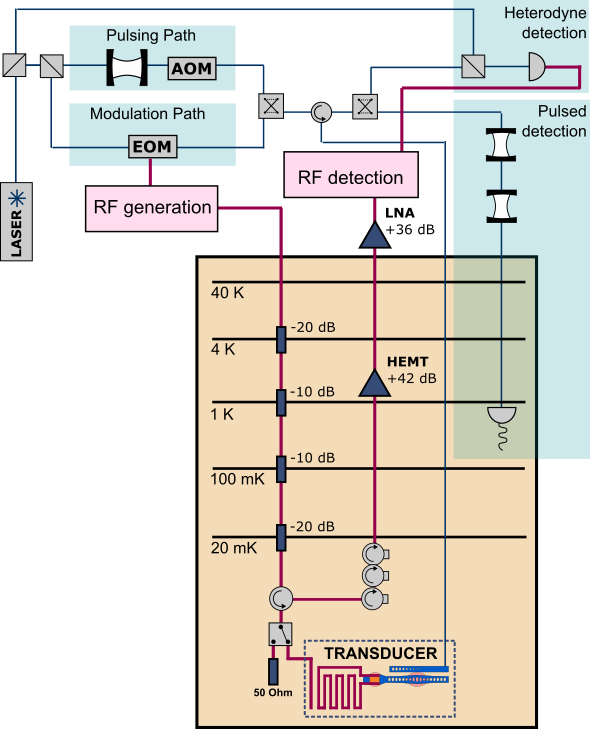}
\caption{\textbf{Diagram of optical and microwave setup.} Our experimental setup consists of optical and microwave inputs and outputs to the transducer mounted on the MXC plate of a dilution refrigerator. The optical input passes either through the \textit{pulsing path} which consists of a filter cavity and an acousto-optic modulator (AOM), or the \textit{modulation path} consisting of an electro-optic modulator (EOM). The light is sent into the transducer through a circulator, and is coupled into the transducer optical waveguide using a lensed fiber. The output path goes either to a heterodyne detection setup or passes through two Fabry-Pérot filters to filter out the pump light before being measured by an superconducting nanowire single photon detector (SNSPD).}
\label{fig:si_1}
\end{figure*}

As shown in Figure \ref{fig:si_1}, our experimental setup consists of a microwave and optical interface for the transducer. It is an adaptation of the experimental setup described in our previous work \cite{Weaver2024}. In the updated setup, a circulator is added at the mixing chamber (MXC) stage of the dilution refrigerator to enable measurement of the transducer in reflection. Additionally, a microwave switch allows switching between the transducer and a 50-Ohm terminator, which is used to characterize the input attenuation as described in Section \ref{SI:50ohm} . 

Optical signal photons at the cavity frequency are coupled from the on-chip optical waveguide to a lensed fiber that is routed out of the dilution refrigerator. The corresponding fiber coupling efficiency is $\eta_{\rm{fiber}}$. During pulsed experiments, the red- or blue-detuned pump light is then filtered from the signal photons using two fiber coupled Fabry-Pérot filters with a total efficiency of $\eta_{\rm{filter}}$,  after which the signal photons are detected by a single photon detector (SNSPD) inside the dilution refrigerator with efficiency $\eta_{\rm{SNSPD}}$. The total optical detection efficiency, defined as $\eta_{\rm{det}}=\eta_{\rm{fiber}} \eta_{\rm{filter}}\eta_{\rm{SNSPD}}$, is 1.1 $\%$ for the pulsed measurements performed on the 1D transducer and 1.3 $\%$ for the 2D transducer measurements. The difference is attributed to slight changes in the SNSPD and filter efficiencies.

\subsection{\label{SI:resonators}Resonator Characterization}
\begin{figure*}
\includegraphics[width=0.5\linewidth]{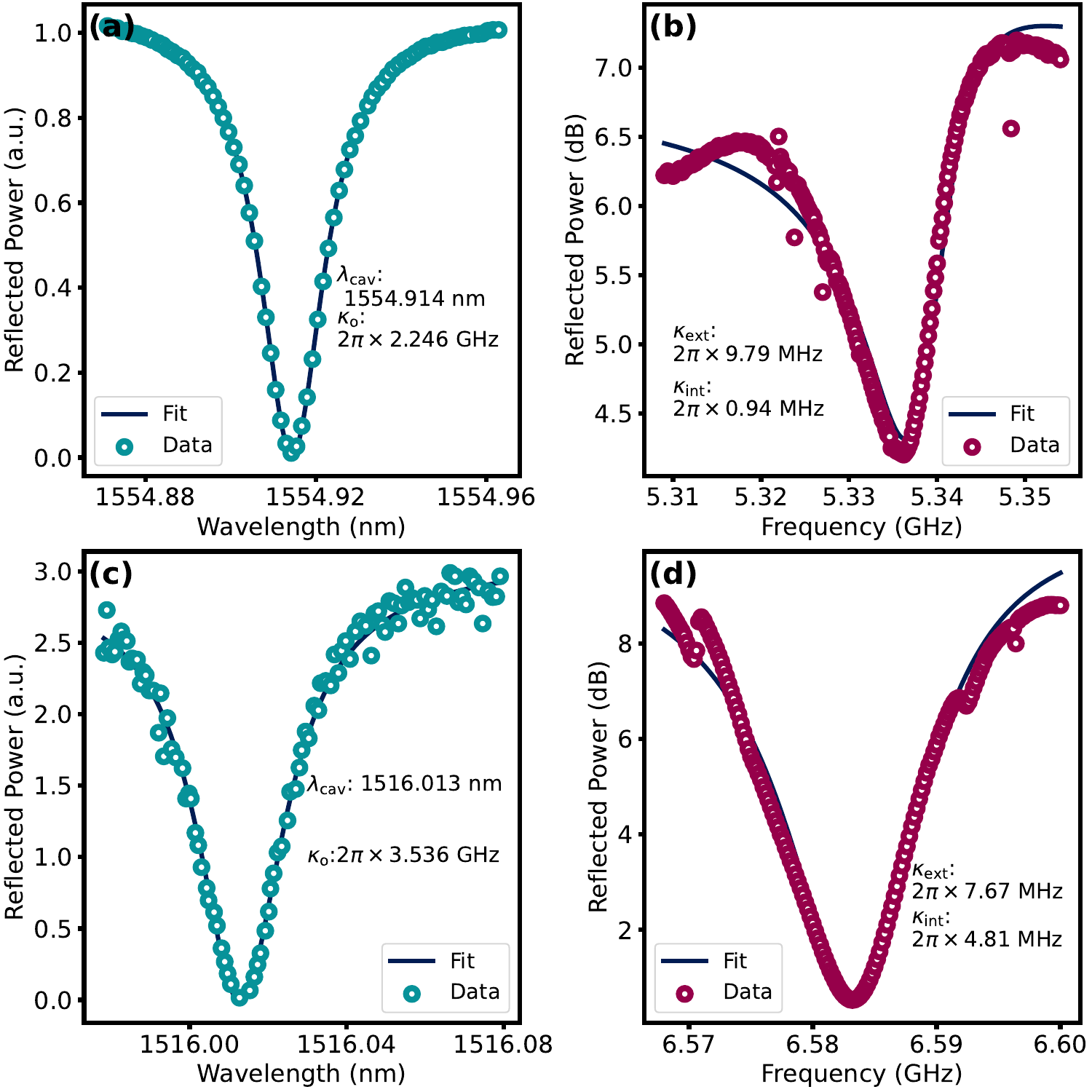}
\caption{\textbf{Characterization of the optical and microwave resonators.} \textbf{(a)} Reflection spectrum measured by sweeping a tunable laser across the optical resonance of the 1D optical cavity. The optical linewidth $\kappa_{\rm{o}}$ = $2\pi\times2.3$~GHz $< \omega_{\rm{m}}$ makes it possible to operate the device in the sideband-resolved regime. \textbf{(b)} Microwave power measured in reflection from the superconducting microwave resonator of the 1D device. \textbf{(c)} Same as panel (a) but for the 2D optical cavity. \textbf{(d)} Same as panel (b), but for the microwave resonator of the 2D transducer device.}
\label{fig:SI_resonators}
\end{figure*}

Figure \ref{fig:SI_resonators} shows the spectra of the devices' optical and microwave resonators. The data was acquired in reflection at millikelvin temperature with the same experimental setup described in Supplementary Material \ref{SI:setup} for both 1D and 2D devices. The optical spectrum is obtained by sweeping a CW tunable laser across the cavity's resonance, while monitoring the return power after the optical circulator. The microwave spectrum is obtained from the amplitude of the parameter $S$, measured by a VNA connected to the MW input and output lines of the refrigerator. While both optical cavities are nearly critically coupled: $\eta_{\rm{o}} = \kappa_{\rm{o,ext}}/ (\kappa_{\rm{o,ext}} +\kappa_{\rm{o,int}})$ = 0.54 (0.5) for the 1D (2D) device, the microwave resonators feature quite different overcoupling factors: $\eta_{\rm{e}} = \kappa_{\rm{e,ext}}/ (\kappa_{\rm{e,ext}} +\kappa_{\rm{e,int}})$ = 0.91 (0.62). The microwave resonators were tuned away from the mechanical frequency of the devices to facilitate the fitting procedure.

\subsection{Determining CW Transduction Efficiency}
\label{SI:CW}

We determine the CW transduction efficiency of the 1D and 2D transducer by performing a four port VNA-measurement as described in Andrews et al. \cite{Andrews2014}. From the measured scattering parameters, the transduction efficiency is calculated using \cite{Weaver2024}: 

\begin{equation}
    \eta_{\rm{trans,CW}}=2\alpha\frac{|S_{\rm{oe}}||S_{\rm{eo}}|}{|S_{\rm{ee}}||S_{\rm{oo}}|}
\end{equation}

Here, the pre-factor 2 comes from the fact that two EOM-sidebands are generated, but only one contributes to $|S_{\rm{eo}}|$. The pre-factor $\alpha$ compensates for the reduced optical reflection ($|S_{\rm{oo}}|$) measured when the carrier is red-detuned by the mechanical frequency compared to a fully off-resonant tone. 

While the pre-factor $\alpha$ was not determined experimentally, its value can be estimated by evaluating the reflection of the sideband at the cavity frequency using $\kappa_{\rm{o,e}}$ and $\kappa_{\rm{o,i}}$. The complex reflection R is given by \cite{Aspelmeyer2014}:

\begin{equation}
\mathcal{R}=\frac{(\kappa_{\rm{o,i}}-\kappa_{\rm{o,e}})/2-i\Delta}{\kappa_{\rm{o}}/2-i\Delta}
\end{equation}

Now we use the fact that both sidebands created by an amplitude EOM have the same phase, and $\Delta=0$, to write an approximation for $\alpha$:

\begin{equation}
\alpha =\frac{|S_{\rm{oo}}|_{\rm{on,resonance}}}{|S_{\rm{oo}}|_{\rm{off,resonance}}} \approx \frac{1}{2}(1+|\mathcal{R}|)
\end{equation}

Plugging in the measured values for $\kappa_{\rm{o,i}}$  and $\kappa_{\rm{o,e}}$ we find a value of $2\alpha$ for the 1D (2D) transducer of $2\alpha_{\rm{1D}}$=1.04 ($2\alpha_{\rm{2D}}$=1.00). We use these values to calculate the transduction efficiencies found from the measured scattering parameters. 

\subsection{Calibration of Microwave Input Attenuation}
\label{SI:50ohm}

To measure pulsed transduction efficiency the number of microwave input photons is calibrated using the total microwave input attenuation ($\eta_{\rm{MW}}$). The pulsed transduction efficiency ($\eta_{\rm{trans,pulsed}}$) is defined as \cite{Weaver2024}:

\begin{equation}
\eta_{\rm{trans,pulsed}}=\frac{n_{\rm{det}}\hbar\omega_{\rm{drive}}}{\eta_{\rm{MW}}\eta_{\rm{det}}P_{\rm{pulse}}t_{\rm{pulse}}}
\end{equation}

where $n_{\rm{det}}$ is the mean number of detected photons per pump pulse and $P_{\rm{{pulse}}}$,$t_{\rm{pulse}}$ and $\omega_{\rm{drive}}$ describe the power, pulse length and frequency of the microwave drive pulse.  

We determine $\eta_{\rm{MW}}$  by first calibrating the gain of the output line, using a method adapted from \cite{Hease2020}. We change the temperature of the mixing chamber stage and measure the power spectral density (PSD) of the thermal noise produced by a 50-Ohm terminator connected to the same switch as the transducer microwave line. Fitting the measured PSD yields a value for the gain of the output line and its added noise. Next, the total attenuation between the microwave input and output lines is measured reflecting off of the open microwave cryoswitch using a VNA. By subtracting the output gain from the total attenuation, the input attenuation from the input of the fridge to the 50-Ohm terminator is calculated. Finally, the attenuation between the switch and the resonator of the transducer can be determined by subtracting measurements of total attenuation reflecting off an open switch port and off the transducer. With the above procedure, we determine the total input attenuation for the 1D transducer measurement to be -132.4 dB and -127.1 dB for the 2D transducer measurement. This includes coaxial cables, microwave switches and attenuation at room temperature as well as in the dilution refrigerator.  

\subsection{\label{SI:eta_em}Theoretical Model for Electromechanics}

We use a simplification of the model outlined by Han et al.~\cite{Han2021} to simulate the time dynamics of the energy transfer between different modes of our transducer. This model is described in more detail in the Supplementary Information of our previous work \cite{Weaver2024}. As we operate both transducers in a low opto-mechanical cooperativity regime ($C_{\rm{om}}\ll 1$), the occupation of the optical cavity mode has a negligible effect on the phonon population in the mechanical resonator. We therefore only include the microwave and mechanical modes in our model.

\begin{figure*}
\includegraphics[width=0.65\linewidth]{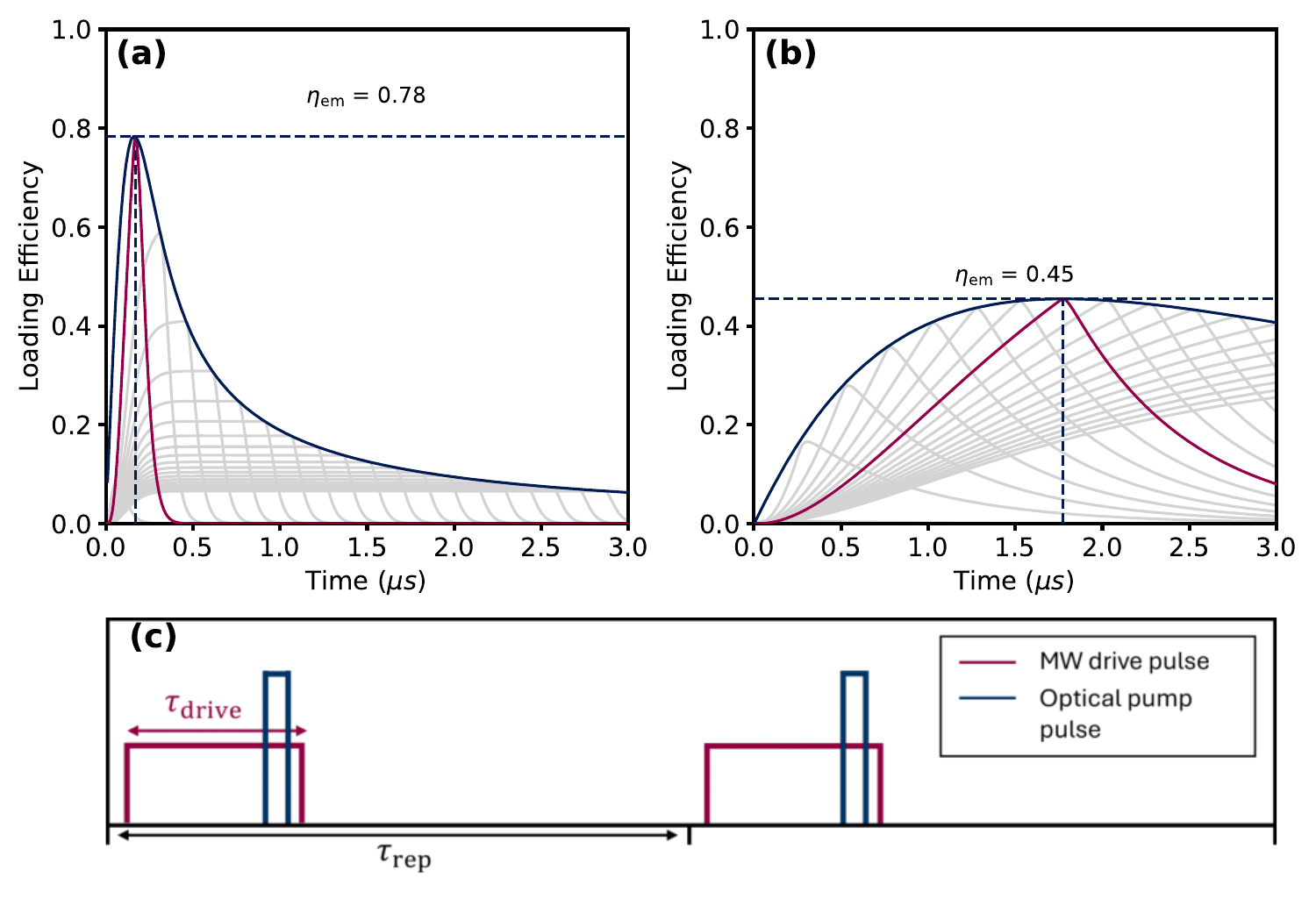}
\caption{\textbf{Simulated phonon occupation and electromechanical loading efficiency $\eta_{\rm{em}}$.} (\textbf{a}) Loading efficiency of the 1D transducer. We simulate the effect of microwave drive pulses of different lengths $\tau_{\rm{drive}}$ on the dynamics of the transducer phonon population. Each microwave pulse contains one photon, so the peak phonon population reached for each drive pulse is equal to the maximum electromechanical loading efficiency $\eta_{\rm{em}}$ for that pulse. The different drive pulses are represented by the grey traces. At $t = \tau_{\rm{drive}}$, the drive pulse is turned off and the phonon occupation decays. The dark blue line represents the envelope of the maximum phonon populations reached with different drive pulses. The peak of the envelope corresponds to the optimal drive pulse length and loading efficiency. We find $\eta_{\rm{mw}}$ = 0.78 for the 1D transducer. (\textbf{b}) Same as panel (a) but for the 2D transducer, leading to a maximum electromechanical loading efficiency $\eta_{\rm{mw}}$~=~0.45. (\textbf{c}) Schematic diagram of the pulse sequence for a pulsed transduction measurement. A microwave drive pulse of optimal length $\tau_{\rm{drive}}$ is periodically sent to the device with a repetition time $\tau_{\rm{rep}}$, and upconverted to an optical signal via a 40-ns long red-detuned optical pump.}
\label{fig:si_2}
\end{figure*}

Using the measured values of $\kappa_{\rm{e}},\kappa_{\rm{m}}, g_{\rm{em}}$ for both transducers, we calculate the occupation of the mechanical mode over time, when driving with a single microwave photon. By varying the microwave pulse length, we obtain the traces shown in Figure \ref{fig:si_2} . For a specific optimum pulse length highlighted in pink, the phonon population (or loading efficiency) is at a maximum. Figure \ref{fig:si_2}a (\ref{fig:si_2}b) shows the results for the 1D (2D) transducer. The 1D transducer has faster dynamics than the 2D transducer, as well as a higher loading efficiency  ($\eta_{\rm{em}}=0.78$ versus $\eta_{\rm{em}}=0.45$). The simulated optimal microwave pulse length is also used as a starting point to experimentally fine-tune the parameters for which maximum pulsed transduction efficiency is achieved. Figure \ref{fig:si_2}c shows a schematic diagram of a typical pulsed transduction experiment, where a microwave pulses of length $\tau_{\rm{drive}}$ is sent to the device with a repetition time $\tau_{\rm{rep}}$, and upconverted via an optical 40-ns long pump. 

\subsection{Device Parameters for 1D and 2D devices}

The collected experimental parameters for the two different designs of integrated transducers can be found in Table \ref{SI:table}. The reported mechanical linewidth is the lowest value obtained across measurements performed either with low-power CW or pulsed  optical pumps, in order to obtain the closest estimation of its intrinsic value, excluding broadening effects. The CW transduction efficiency is measured for an equivalent optical pump power in the optical waveguide of 2 $\mu$W. The single-photon optomechanical coupling rate $g_{\rm{0}}$ for the 1D device is obtained from the optomechanical scattering probabilities measured with 40-ns-long red-detuned optical pulses, while for the 2D device the parameter was obtained by fitting the trend of the optomechanical cooperativity $C_{\rm{om}}$ for increasing CW optical powers.

\begin{table*}[]
\centering
\begin{tabular}{l|l|c|c|r}
 Parameter Name & Parameter Description & 1D & 2D & Units\\
 \hline
 $\omega_{\rm{m}} / 2 \pi$ & Mechanical frequency & 5.213 & 6.461 & GHz\\
 $\omega_{\rm{o}} / 2 \pi$ & Optical frequency & 192.81 & 197.75 & THz\\
 $\kappa_{\rm{e}} / 2 \pi$ & Electrical linewidth &$10.73(12)$& $12.480(77)$ &MHz\\
 $\kappa_{\rm{m}} / 2 \pi$ & Mechanical linewidth & $64.4(19)$ & $21.60(30)$ &kHz\\
 $\kappa_{\rm{o}} / 2 \pi$ & Optical linewidth &$2.2460(50)$& $3.536(50)$ &GHz\\
 $\eta_{\rm{e}} \equiv \frac{\kappa_{ee}}{\kappa_{e}}$ & Electrical resonator coupling &$0.912(14)$& $0.6146(55)$ &\\
 $\eta_{\rm{o}} \equiv \frac{\kappa_{oe}}{\kappa_{o}}$ & Optical resonator coupling &$0.540(2)$&$0.500(12)$&\\
 $\eta_{\rm{trans,CW}}$ & CW transduction efficiency& $10.66(51) \%$&$8.37(70)\%$&\\
 $ BW_{\rm{CW}} $ & CW microwave bandwidth & $3.22(48)$ & $0.229(10)$ & MHz\\
 $C_{\rm{em}}$ & Electromechanical cooperativity & $11.0(16)$ & $9.56(46)$ & \\
 $g_{\rm{em}} / 2 \pi$ & Electromechanical coupling rate &$2.81(23)$& $0.803(20)$&MHz\\
 $g_{0} / 2 \pi$ & Single-photon optomechanical coupling rate &$1.21(13)$ MHz& $720.5(27)$ kHz &\\
 $\eta_{\rm{em}}$ & Simulated electromechanical loading efficiency &0.78&0.45&\\\hline
\end{tabular}
\caption{\textbf{Table assembling the parameters of 1D and 2D integrated microwave-to-optics transducers.}}
\label{SI:table}
\end{table*}

\end{document}